# Sample size and power calculations for observational comparative studies: methods and software

*Chengxin Yang[1,2], Jay B. Lusk[2,3,4,5], Bo Liu[6], Xiaoxiao Zhou[7], Brian Mac Grory[2,8,9], Fan Li[2,6]*

1. Duke University Department of Biostatistics and Bioinformatics
2. Duke University Observational Research Building Interdisciplinary Therapeutic Advances (ORBIT) Hub
3. University of Texas Southwestern Medical Center Department of Neurology
4. University of Texas Southwestern Medical Center Department of Internal Medicine
5. University of Texas Southwestern Peter J. O’Donnell Jr. School of Public Health, Department of Health Economics, Systems, and Policy
6. Duke University Department of Statistical Science
7. The University of Alabama at Birmingham Department of Biostatistics
8. Duke University Department of Neurology
9. Duke Clinical Research Institute

**Correspondence**: Fan Li, fl35@duke.edu, Duke University Department of Statistical Science

## Abstract

- Observational studies are increasingly used for comparative effectiveness research, but corresponding methods to determine power and sample size are underutilized.
- Power calculations can be useful to inform the design of prospective and retrospective observational studies.
- Adjusting for confounding in observational studies inflates the variance of estimated treatment effects, requiring larger samples than a randomised trial would need, making power calculations based on methods used for randomized trials overly optimistic.
- A statistical method for sample size and power calculation that requires only a few interpretable inputs is illustrated for continuous, binary, and time-to-event outcomes, and is implemented in a four-step procedure with a free online calculator.
- Power calculations in observational studies involve assumptions that should be transparently reported and justified with preliminary or prior data.

Observational studies are a cornerstone of comparative effectiveness research. Researchers increasingly turn to observational data (e.g. electronic health records, claims databases, disease registries, and prospective cohorts) to identify important associations in real-world clinical practice, probe sources of heterogeneity, uncover signals of harm, and if strong assumptions are met, estimate the causal effects of treatments. This practice has been formalised under the framework of *target trial emulation*[1] [2], in which an observational study is explicitly designed with reference to a hypothetical randomised controlled trial (RCT) to understand and mitigate common sources of bias in observational designs.

A key element of study design is sample size and power analysis, which aims to quantify the uncertainty in estimating a target treatment effect, so that a hypothesis test has an adequate chance to discover the effect if it is present. The canonical statement of a sample size calculation for a prospective study is: *“For detecting a treatment effect of size $\theta$ using a level-$\alpha$ test, the minimum sample size to achieve a power of $(1-\beta)$ is $N$”*. For a retrospective study with existing data, this framework is in reverse: *“Given a sample size of $N$, the power of detecting an effect size $\theta$ using a level-$\alpha$ test is $(1-\beta)$”.* The two analyses are statistically equivalent and thus are commonly referred to interchangeably as *power analysis*.

Power analysis is required in most study designs, grant proposals, and statistical analysis plans in clinical research[3] [4]. Theoretical and applied frameworks are well established in RCTs; however, they are less developed and reported for observational studies. We conducted a PubMed search of observational comparative effectiveness studies published in *BMJ*, *NEJM*, *JAMA*, *Lancet*, and *Annals of Internal Medicine* between October 1, 2021 and October 1, 2026: among 18 prospective and 222 retrospective studies, only 12 (67%) and 13 (6%) reported a power calculation, respectively. One reason for this marked under-utilization compared to RCTs is the lack of accessible and principled corresponding statistical methods. Specifically, confounding adjustment in observational studies inflates the variance of estimated treatment effects; directly applying power formulas for RCTs ignores the inflation and therefore would *underestimate* the sample size, leading to underpowered studies. However, how to quantify that inflation in the design stage of a study is challenging. Our literature review reveals three approaches. The first approach uses individual data to calculate a single factor to quantify the variance inflation relative to the target randomised trial;[5] however, individual data are often not available and thus in practice users usually adopt an *ad hoc* variance inflation factor (e.g., 20%) irrespective of the study features, which often biases the required sample size. The second approach simulates individual data matched to pre-specified summary characteristics of the proposed study[6] but usually relies on opaque and unjustified data-generating models, which are sensitive and subject to selective inclusion of prior data inputs. The third approach, recently developed in Liu et al.[7] and Yang et al.[8], rests on a rigorous statistical foundation and provides analytical formulas that require, additional to the canonical inputs of RCTs, only one or two interpretable inputs that characterize the study features. More comparisons between the methods will be given in the discussion. This article provides an accessible introduction to the third method, which is easy to interpret, implement and conduct sensitivity analysis, regardless of whether individual data are available. We focus on the interpretation and specification of inputs and practical guidance for users. We describe the method for continuous, binary, and time-to-event outcomes and illustrate it with three real-world examples.

# WHY IS POWER ANALYSIS NEEDED FOR OBSERVATIONAL STUDIES?

For studies that prospectively enroll study subjects, the argument for power calculation is identical to that for RCTs: resources must be allocated before data collection begins, and an underpowered study wastes those resources while failing to answer the scientific question. Similarly, an overpowered study wastes resources by enrolling more subjects than needed, delays study reporting, and increases the odds of clinically unimportant estimates appearing meaningful. For retrospective studies with existing data, however, the view is split. We hold a similar view to Riley et al. (stated in the setting of predictive modeling): “when an existing dataset is already available (such that sample size is already defined), the calculations can be used to identify if the sample size is sufficient to estimate the overall outcome risk or the mean outcome value”.[4] In contrast, Hernán argues that power analysis is not needed for existing data and that investigators should instead conduct the study however imprecise the estimates could be, and then pool them with those of other research teams.[9] Hernán highlights that observational studies do not “detect”, but rather “estimate” a causal effect, and that quantification of uncertainty (e.g. 95% confidence intervals) is most informative. We agree that power calculations should not be used to argue against carrying out an observational study simply because it is underpowered. However, hypothesis testing and confidence intervals are two sides of the same coin from a statistical perspective: a two-sided *level-*$\alpha$ hypothesis test rejects a null hypothesis value if and only if that value falls outside the corresponding $1 - \alpha$ confidence interval; studies with higher power equivalently have narrower confidence intervals. Therefore, in studies with existing data, power can equivalently mean “how precisely can we estimate the effect of interest given available data” instead of “how likely are we to ‘detect’ a true causal effect.”

Pooling many imprecise studies is conceptually attractive but can be difficult to implement in practice. Even with existing data, each of these studies still requires substantial resources, because analysis planning, data curation, and confounding adjustment take time and expertise. In fact, publication bias is a main concern in clinical research:[10-12] statistically insignificant estimates often remain unpublished unless they happen to be striking, so studies available for pooling may be a selective subset that yields a biased pooled estimate. Independent research teams may also not follow, or even know of, one another’s protocols, and studies that differ in eligibility criteria, outcome definitions or follow-up cannot always be meaningfully pooled. Hernán suggests that a master protocol shared across research teams can resolve this problem, but a protocol expected to deliver a precise pooled estimate has to determine how many such imprecise estimates are needed, which is exactly the question that a power calculation answers.

More importantly, several practical considerations support the use of power calculations for observational studies with existing data. First, power analysis assesses the feasibility of a study, that is, whether a data source is large enough for the scientific question at hand, and thus supports better study design. Investigators often have access to multiple data sources that differ in which clinical and scientific questions they can answer and to what extent. For example, Medicare claims cover almost the entire United States population above the age of 65 and thus offer a very large sample, but findings may not generalise to younger patients; in contrast, some commercial insurance claims databases cover a broader age range but are much smaller, containing only a small subset of the beneficiaries of Medicare and other insurance plans. Understanding the power of an observational analysis of each data source helps the investigator to critically navigate the tradeoff between generalisability and precision. Another example is given later in Example 2. Second, access to most of these large databases involves data use agreements, licensing fees, or computational costs that often scale with the size of the data requested. Power calculations can therefore also be helpful to understand how much data investigators need to test their hypothesis with an appropriate degree of precision, enabling cost-efficient database selection and data acquisition. Finally, even when acquisition costs are not a concern, power analysis on carefully pre-specified hypotheses helps set realistic expectations and effectively allocate limited research resources. Funders of scientific research commonly ask for power calculations, and while we agree with Hernán that, in principle, limiting scientific research to only questions that are “appropriately powered” is problematic, in practice the monetary, computational, and human resources available for scientific inquiry are limited, and meaningful power calculations can make those decisions more rational and informed by quantitative evidence.

A common belief is that power analysis is unnecessary for large databases, such as nationwide Medicare claims. However, the information that a database carries for a specific question is determined not by its size alone but by the number of eligible patients, the number of events of scientific interest, and the comparability of the treatment groups. For example, in a study of new users of a recently approved drug, only a small fraction of patients may be eligible. A rare outcome can also yield imprecise estimates regardless of the size of the database. Furthermore, confounding adjustment reduces the information when many patients have few counterparts in the other group, such as in a matching study where a large fraction of subjects remain unmatched, or in an instrumental variable analysis with a weak instrument. Moreover, a study that prespecifies multiple endpoints, comparisons, or subgroups generally needs to split the type I error rate among its tests, and thus requires more patients than a single test would. Power analysis therefore tells investigators not only whether a database can answer a question, but also how many questions it can answer with adequate precision.

Importantly, power calculation must be conducted prior to the statistical analysis of a study[13], in particular, before accessing the outcome data. On the contrary, a post-analysis or post-hoc power calculation is forbidden (more discussion in Table 1). Table 1 summarises examples of when power calculations should and should not be applied to observational studies.

**Table 1:** Examples of appropriate and inappropriate uses of power analysis for observational studies

| Use Case | Appropriate Use? | Comments |
| --- | --- | --- |
| Confirmatory studies for testing specific hypotheses about a treatment effect with considerable existing knowledge from trials or similar observational studies | Yes: a power analysis ensures the proposed study and data source have adequate sample size to provide a meaningful test of the hypotheses and allows context to be provided to future neutral results | Akin to a phase III trial where phase I and II trials have already generated evidence for a hypothesis |

| Use Case | Appropriate Use? | Comments |
| --- | --- | --- |
| Exploratory or early-stage studies with limited prior knowledge about a clinical hypothesis, particularly on rare and severe diseases on which RCTs are often not feasible | Maybe: proposals for such studies should be determined on a case-by-case basis. A power analysis still informs the minimal size needed to estimate a treatment effect with given precision, but a study should not be rejected simply because of a lack of power | Akin to phase I or II trials, where the primary purpose is to generate as much clinical knowledge as possible. Controls constructed from historical data or real-world data may be considered to increase the sample size.[14 15] Considerations around power can enter into such studies, for example more limited studies can be used to estimate the variance of a key data element which will inform power calculations for a future study |
| Post-hoc (or observed) power analysis, which calculates power *after* an analysis has already been run, using the effect size estimated and its associated variance in the sample to estimate what the power “was” to detect that effect | Strictly no: this amounts to statistical malpractice and should be ***forbidden under all circumstances*** | The reasoning of “the test was non-significant and thus check if it was underpowered” is circular: a non-significant result *guarantees* a low observed power estimate. Post-hoc power analysis cannot tell anything beyond what the p-value has already told |

## INPUTS FOR POWER CALCULATIONS IN OBSERVATIONAL STUDIES

Under a few mild assumptions about the data generating model, Liu et al.[7] shows that users only need two inputs additional to the canonical inputs in RCTs to determine the power or sample size for standard causal estimands in observational studies. The underlying estimator is a propensity score weighting estimator. The propensity score,[16] the probability of receiving the active treatment given a patient’s characteristics, is assumed to follow a logistic model and the outcome is assumed to follow a flexible semiparametric model that does not limit the exact form of the outcome-covariate relation.[17] Importantly, Liu et al’s method does not place assumptions on the number and distributions of covariates, as long as there is at least a moderate number (e.g. more than five) of covariates, which is the norm in observational studies. Readers interested in the technical aspects of this method are directed to Liu et al. for further details. Below, we describe the inputs that users must pre-specify and discuss practical approaches to determine these inputs, organized by the type of outcomes.

### Continuous outcomes

*Input 1. Estimand:* the target treatment effect, determined by the type of the outcome and the *target population*.[18] For a continuous outcome, the most common estimand is the average treatment effect, which is the difference in the counterfactual average outcome had all patients in a target population been assigned to the treatment versus all assigned to the control. Three target populations are the most common, and each is paired with a specific estimand.

(i) The *overall population:* the population represented by the entire study sample. The corresponding estimand is the average treatment effect (ATE), which is usually estimated via the inverse probability weighting (IPW),[19] matching on the entire sample,[20] or fitting a regression model of the outcome on the treatment indicator and covariates to the entire sample.

(ii) The *overlap population*: the population at highest clinical equipoise to receive either treatment. The corresponding estimand is the average treatment effect for the overlap population (ATO), which is usually estimated via the overlap weighting (OW)[21 22] or optimal propensity score matching that excludes unmatched patients.[23] The IPW method that trims extreme weights[24] corresponds to an estimand closer to ATO than ATE, especially when there are many patients with extreme weights.

(iii) The *treated population*: the population who received the treatment. The corresponding estimand is the average treatment effect on the treated (ATT), which is obtained via reweighting[21] or regression-based imputation[25] or matching[26] solely for the treated subjects.

In RCTs, these estimands are numerically equivalent. In observational studies, the discrepancy between these estimands increases as the similarity in the covariates between the treatment and control groups (i.e. overlap) decreases. In the case of poor overlap, ATO requires substantially fewer study subjects to detect the same effect size than ATE or ATT. Accordingly, clinicians should refine the clinical question carefully prior to developing their analytic plan, then use domain knowledge to determine the target population and estimand of interest that maps to that clinical question. For example, in an analysis comparing the effectiveness of surgical versus nonsurgical treatment of appendicitis, overlap is likely to be poor: most nonsurgical patients will have a much better prognosis than patients who receive surgery, and only a subpopulation is truly at equipoise to receive either surgery or nonsurgical treatment. In such circumstances, the ATO estimand would be compelling. Alternatively, in circumstances where the effect of a treatment policy upon the entire population is of maximal clinical interest (e.g. a policy of removing a given drug from the market and substituting it with a competitor), ATE might be more appropriate, although it requires a larger sample to obtain a similarly precise effect estimate if many patients are not at equipoise. This is principally a clinical decision rather than a statistical one, and involves careful discussion between clinicians, methodologists, statisticians, and other stakeholders. Note that each analysis method, e.g. a specific propensity score algorithm, is designed for a specific estimand. Therefore, investigators shall always first specify the target estimand and then choose the analytical method accordingly rather than the reverse.

*Input 2. Type I error rate (denoted as $\alpha$ or alpha):* the probability of incorrectly rejecting a true null hypothesis. Alpha is commonly set to 0.05 for two-sided tests or 0.025 for one-sided tests. When multiple hypothesis tests are conducted, corrections (such as the Bonferroni correction, which divides alpha by the number of comparisons) are applied to yield an adjusted alpha. Alpha is not derived from the data but is set by the investigators as a threshold reflecting the tolerance for false-positive results.

*Input 3. Power:* the probability that a false null hypothesis is appropriately rejected, defined as one minus the type II error rate (denoted as $\beta$ or beta). The desired power is not derived from the data but is set by the investigators as a threshold reflecting the tolerance for false-negative results. The power is usually set to 80% or 90%; a higher power lowers the risk of failing to reject a false null hypothesis but requires a larger sample size.

*Input 4. Effect size or Cohen’s d:* a dimensionless figure that reflects the treatment effect on the original outcome scale divided by the standard deviation (SD) of the outcome, also known as the Cohen’s d. A Cohen’s d of 0.10 reflects an increase of 1/10 SD in the outcome in the treatment group versus the control group. For example, if the SD of 6-month change in systolic blood pressure is 15 mmHg and the treatment changes the 6-month systolic blood pressure by 5 mmHg relative to the control, Cohen’s d would be 5/15 = 0.33.

*Input 5. Treatment proportion:* the fraction of patients who receive the treatment of interest. This can be pre-specified for a prospective study or estimated directly from preliminary data in a retrospective study. With other inputs being fixed, a balanced design with 50% of patients in the treatment group requires the smallest sample size.

*Input 6. Attrition rate:* the percentage of patients in the planned study who, for whatever reason, end up providing no usable data for the analysis. For example, in a prospective study, some enrolled patients may withdraw before the end of the study; in a retrospective study, many patients may appear in a database, but only some of them have the key variables necessary for outcome ascertainment recorded.

*Input 7. The overlap coefficient (denoted as $\varphi$, unique to observational studies):* a measure of how similar patient characteristics are between the treatment and control groups. It ranges from 0 to 1 with smaller $\varphi$ indicating less overlap: $\varphi = 1$ represents the ideal setting where covariates are as balanced between the groups as in an RCT, and $\varphi = 0$ means that the two groups are completely separated. Among the various measures of overlap, we recommend adopting the overlap coefficient[27] in Yang et al.,[8] which has a matching interpretation: in two groups of equal size, $\varphi$ is the fraction of treated patients who could be paired one-to-one with control patients who have the same propensity score. For a retrospective study with existing data, the overlap coefficient can be empirically calculated from patients’ covariates and the treatment they received (the algorithm is described in the supplement). In the absence of existing data, users can specify the overlap coefficient based on prior studies or clinical knowledge, following this heuristic rule of thumb: $\varphi < 0.5$, (0.5–0.65), (0.65–0.75) and $> 0.75$ corresponding to very poor, poor, moderate, and good overlap, respectively. These cutoff points are selected according to the shape of the underlying propensity score distributions, which is visualized in the online calculator. For reference, Table 2 gives the overlap (and confounding) coefficients estimated from four widely studied public observational datasets. We also recommend users to report power results with an overlap coefficient of 0.60, 0.70, and 0.80 for sensitivity analysis.

*Input 8. The confounding coefficient (denoted as $\rho^2$, unique to observational studies):* a measure of the strength of confounding by observed covariates. Specifically, it quantifies the question: “*does a patient’s likelihood of receiving the treatment, as predicted from their characteristics, track their outcome had they received the treatment?”* If it does, the same clinical picture that led a physician to choose (or withhold) treatment is also shaping the patient’s outcome, meaning the comparison between treated and untreated groups is confounded by that shared cause, not just reflecting the effect of the treatment on the outcome. $\rho^2$ ranges from 0 to 1, with 0 corresponding to no confounding (e.g. RCT) and larger values meaning stronger confounding. The confounding coefficient can be calculated from existing data given an assumed model relating the outcome to the covariates. Benchmarking in real studies (Table 2) and extensive simulations[7] show that $\rho^2$ is usually small; moreover, with moderate or better overlap, the power is generally not sensitive to the value of $\rho^2$. Therefore, we recommend the following rule of thumb in practice: set $\rho^2 = 0$ as a reference value, which generally gives a lower bound on the required sample size (or an upper bound on power), and report sample sizes or power at $\rho^2 = 0.01, 0.03$ and $0.05$ for weak, moderate, and strong confounding, respectively.

In summary, Inputs 1-6 are common to RCTs and observational studies. Inputs 7-8 are unique to observational studies, which determine the inflation of sample size due to confounding compared with a target RCT.

**Table 2:** The overlap coefficient and confounding coefficient, computed from four widely studied public observational datasets as benchmarks. More information on the data is given in the supplementary material.

| Study (sample size) | Context (treatment / outcome) | Overlap coefficient | Confounding coefficient |
| --- | --- | --- | --- |
| RHC[28] (5,735) | Right heart catheterization →<br>30-day survival, critically ill patients | 0.545 | 0.000 |
| NHEFS[29] (1,566) | Smoking cessation →<br>weight change (1971–82) | 0.763 | 0.037 |
| Birthwt[30] (189) | Maternal smoking →<br>infant birth weight | 0.640 | 0.008 |
| Lindner[31] (996) | Abciximab + PCI →<br>6-month cardiac-related cost | 0.742 | 0.003 |

## Binary outcomes

For a binary outcome, the target estimand in Liu et al.[7] is the risk difference, which is numerically the same as the average treatment effect, and thus the method is the same. Compared with continuous outcomes, the only difference is the specification of the effect size: instead of a single Cohen’s d (Input 4), two inputs are needed.

*Input 4’ (effect size) for binary outcomes:* the rate (or risk) of the outcome in the control and the treatment group, respectively. For example, in planning a prospective study of a new drug to prevent post-surgical infection, the investigator knows the infection rate in patients receiving standard care is 20% from prior data and hypothesizes the new drug will reduce this to 15%; so the hypothesized treatment effect is a risk reduction of 5 percentage points. Note that the current power calculation method is not applicable to another common estimand, the risk ratio.

## Time-to-event outcomes

Yang et al.[8] extended the method to time-to-event outcomes. The target estimand is the marginal hazard ratio (HR)[32], which compares the rate at which an event happens in the treatment group with that in the control group in a target population. In observational studies, the marginal HR is usually estimated via a Cox proportional hazards model[33] with the treatment status being the only predictor, applied to a propensity score weighted or matched sample. As with continuous and binary outcomes, the choice of target population pairs with the choice of the propensity score method. Besides the effect size (Input 4’’), time-to-event outcomes further require users to specify two event rates (Input 9) for power calculations; but unlike the continuous and binary outcomes, users do not need to specify the confounding coefficient (Input 8).

*Input 4’’ (effect size) for time-to-event outcomes:* the marginal HR, with an HR of 1 being the null and an HR smaller than 1 indicating a beneficial effect of the active treatment if the event is a negative health outcome. For example, a marginal HR of 0.8 for the effect of an antiplatelet drug on rates of major adverse cardiovascular events means that the hazard of having a major adverse cardiovascular event is 20% lower in the treatment group than the control group.

*Input 9. Event rates (time-to-event outcomes only):* the expected proportion of patients in the target population whose event would be observed during follow-up if they received the treatment or the control, respectively. For example, a treated event rate of 25% in the overall population indicates 25% of the study subjects are expected to have their events observed by the end of follow-up had everyone received the active treatment. Because the event rates include only events observed during follow-up, they also reflect censoring (e.g., loss to follow-up), which may differ between the two groups. They can be informed by prior randomised trials and observational studies, together with domain knowledge such as features of the planned data sources.

The above discussion presents sample size in the unit of patients. Randomized trials and prospective observational studies are sometimes planned in the unit of events. The two scales can be converted via a simple relation: the required number of events equals the required number of patients multiplied by the overall event rate, which is the average of the event rates in the treatment and control groups weighted by the proportions of the treated and control arms. Retrospective observational studies are more often planned with the number of patients, which is a natural unit in existing data. Both scales require the same inputs and can be easily converted.

## ONLINE CALCULATOR AND SOFTWARE

We developed a free online interactive calculator at https://www.power-calculator.com. The calculator is applicable to both observational studies and RCTs, which can be viewed as a special case of the former with overlap coefficient being 1 and confounding coefficient being 0. No installation or programming knowledge is required. Users can enter the inputs described above, and the calculator returns the required sample size or the achievable power for a fixed sample size as well as draft text ready for review by clinicians, methodologists, or statisticians. Results update instantly as inputs are adjusted. The calculator produces publication-ready power curves that display sample size or power as a function of effect size, facilitating sensitivity analyses. It also provides a graph of the overlaying propensity score distributions of the two groups, visualizing the covariate overlap. Several toggles allow users to switch between study settings, e.g. the output being sample size or power, sidedness of the test, the outcome being failure or success. Figure 1 shows a screenshot of the online calculator with the inputs of Example 1 below.

For investigators who prefer a programmatic workflow, the same methods are available in the R package **PSpower** on CRAN. The package reproduces all calculations available in the online calculator. In addition, it can compute the overlap coefficient directly from a pilot or existing dataset.

The process of sample size and power calculations for observational studies is summarised in Box 1.

**Box 1: Steps for sample size and power calculation in an observational study**

**Step 1:** Choose the target population and its estimand (ATE, ATO, or ATT)

**Step 2:** Specify the inputs shared with RCTs: type I error rate, power, treatment proportion, effect size (Cohen’s d for continuous outcomes, risks in both groups for binary outcomes, and hazard ratio for time-to-event outcomes), event rates (only for time-to-event outcomes), and attrition rate.

**Step 3:** Specify the two inputs unique to observational studies:

(1) **overlap coefficient:** calculated from pilot data, or informed by prior literature; if unknown, report results over 0.60, 0.70, and 0.80 (poor, moderate, and good overlap) for sensitivity analysis.

(2) **confounding coefficient (only for continuous and binary outcomes):** set to 0 as a reference, with sensitivity analyses over 0.01, 0.03, and 0.05 (weak, moderate, and strong confounding).

**Step 4:** Enter the inputs into the online calculator to produce the sample size or power and associated tables or curves.

# APPLIED EXAMPLES

## Example 1: Binary outcome in a prospective study of a rare disease

*Case Description:* Narayanaswami et al.[34] reported a prospective comparative effectiveness study with a cohort of 78 patients on two treatments – azathioprine and mycophenolate mofetil – for treating patients with myasthenia gravis (MG), a rare autoimmune disorder of the neuromuscular junction. Their results show a substantially higher percentage of patients achieving clinical improvement after two years when treated with mycophenolate mofetil than with azathioprine (47.7% versus 28.1%). However, the study failed to reject the null hypothesis, perhaps because of a small sample size. These results prompt a neurologist to plan a larger cohort study to further test the clinical hypothesis. Suppose the primary outcome is binary: whether a patient achieves clinical improvement after a certain period. Because the effects for (a) the patients at equipoise to receive the two treatments and (b) the patients who received mycophenolate mofetil are both of interest, the ATO and ATT estimands are chosen. Narayanaswami et al. is used as the reference to choose the inputs for the sample size calculation: the hypothesized rate of the outcome in the azathioprine (control) and mycophenolate mofetil group (treatment) is set to 0.28 and 0.48, respectively; the overlap coefficient is set to 0.7 because of the moderate overlap in baseline characteristics in prior studies; the confounding coefficient is set to be 0.01; the attrition rate is set to 5%; and the proportion of the treatment group is set to 0.5. After discussion with clinical stakeholders and statistical scientists, a type I error rate of 0.05 (for a two-sided test) and a target power of 80% is selected. The required sample size is 226 for the ATO (Figure 1) and 279 for the ATT.

*Commentary:* This example represents the design of prospective studies. Because the studied disease is rare with limited prior literature, additional rigorous research with transparent reporting benefits affected patients, and difficulties in obtaining an adequate sample size should not dissuade the community from researching the condition itself. However, a power analysis with inputs informed by a recent study gives a meaningful ballpark for the scale of an ideal study.

## Example 2: Time-to-event outcome in a retrospective study with two candidate databases

*Case Description:* A clinician team plans an observational study comparing the cardiovascular safety of disease-modifying treatments for multiple sclerosis (MS DMT). Given that cardiovascular events would be expected to be rare, the clinical investigators are concerned that differences in cardiovascular risks may not be evident even in a pooled analysis of large clinical trials. The investigators want to know whether one database, Epic Cosmos, is sufficiently large to precisely estimate the effects of different MS DMTs on cardiovascular outcomes and how many classes of MS DMT they can compare. Because cardiovascular risk is a potential source of confounding by indication, the clinicians are interested primarily in patients at equipoise to receive two different MS DMTs, so the estimand selected is the ATO. The primary outcome is the time to the first major adverse cardiovascular event (MACE). Based on prior literature, clinical judgment, and discussion with stakeholders, the investigators consider a 10% increased hazard of MACE (a marginal HR of 1.1) clinically meaningful. Because prior studies show that patients receiving different classes of MS DMT exhibit distinct baseline characteristics, they anticipate poor overlap and set the overlap coefficient at 0.60. They intend to perform three pairwise comparisons between three classes of MS DMT and thus select a Bonferroni adjusted one-sided alpha of 0.0167. For event rates, prior literature reports an incidence of a MACE of about 0.2% per year among people with MS,[35] so they expect about 2% of patients to have a MACE during a 10-year follow-up under either class of MS DMT, given an event rate of 0.02 in both the treatment and control groups. A preliminary query in Epic Cosmos shows roughly similar numbers of users across the three classes, giving a treatment proportion of 0.5 in each pairwise comparison. Based on these inputs, each pairwise comparison requires 250,336 patients to achieve 80% power. The same query in Epic Cosmos shows that 600,000-700,000 patients are potentially eligible. Because each pairwise comparison includes about two-thirds of the anticipated cohort (400,000-467,000 patients), the power of each comparison is 94.8%-97.3%, well above the target 80%.

The investigators then consider another data source, the North American Research Committee on Multiple Sclerosis (NARCOMS) registry, which contains around 42,000 patients. Although much smaller than Epic Cosmos, NARCOMS collects MS-specific information, such as disability level, that is often unavailable in electronic health records and may help control confounding. They consider a marginal HR of 1.3 clinically plausible, and keep the event rate of MACE under the control at 2% while expecting a slightly higher event rate of 2.5% under the treatment. With other inputs staying the same, each pairwise comparison requires 29,733 patients. Since each comparison would include only about 28,000 patients, two-thirds of the registry, the anticipated power is 77.5%, slightly below the target 80%; if the investigators restrict the analysis to two classes of MS DMT (alpha of 0.05), the power increases to 89.2%.

*Commentary:* This example highlights one of the most common uses for power calculations, which is to establish the power of a study given a known size of a database, and it illustrates four teaching points. First, a high power (94.8%-97.3% in Epic Cosmos) at a fairly conservative effect size tells the investigators that sample size should be a relatively low priority in designing the study with Epic Cosmos. Maximising the study validity, such as improving confounding control and maximising the capture of outcomes (e.g. by imposing strict health-system observability requirements at index), is more important, as the surplus power preserves acceptable precision even if such restrictions shrink the analysis cohort. Second, a power calculation informs how many hypotheses a database can afford to test, as adjusting for multiple testing requires larger sample sizes. In Epic Cosmos, three comparisons still yield a power above 90%, whereas in NARCOMS they lower the power slightly below the target 80%. Third, if a database charges a per-entry computational fee (e.g. Truveta or MarketScan), the investigators could limit the cost of study by subsampling to a sample size that gives an acceptable power. Finally, the power calculation with the NARCOMS registry highlights that a power slightly below 80% is not by itself a reason to abandon an analysis. A smaller data source with richer information on confounders, such as NARCOMS, gives wider confidence intervals but perhaps a less biased point estimate of the treatment effect, and thus can still be clinically meaningful.

## Example 3: Time-to-event and continuous outcomes with multiple comparisons in a retrospective study

*Case Description:* A clinician recently read a study by Xie et al. that uses target trial emulation methods to compare the effectiveness of angiotensin converting enzyme inhibitors (ACEi) versus angiotensin receptor blockers (ARB).[36] The investigator is interested in whether the UK Biobank, in which Xie et al. identified 56,231 eligible new users of ACEi, is large enough to compare the cardiovascular effectiveness of individual types of ACEi. Five ACEi are commonly used in the UK, giving 10 pairwise comparisons. Two outcomes are of interest: (i) the change in systolic blood pressure (SBP) at 12 months, a continuous outcome, and (ii) the time to the first MACE, a time-to-event outcome. The 10 comparisons for each of the two outcomes give 20 hypothesis tests, leading to a Bonferroni adjusted two-sided alpha of $0.05/20 = 0.0025$. Because the finding could inform the choice of drugs for a formulary, which would affect every patient who needs an ACEi, that is, the entire population, the investigator selects the ATE as the most appropriate estimand.

Two inputs are shared by both outcomes for power calculations. For the treatment proportion, the investigator refers to the UK prescribing data during the study period for the approximate market share of each ACEi:[37] ramipril (55%), lisinopril (20%), perindopril (10%), enalapril (10%), and captopril (5%), and takes ramipril, the market leader, as the control group. Because a more unbalanced treatment proportion tends to require a larger sample size, the investigator bases the calculation on the most unbalanced comparison to obtain a conservative estimate of sample size; this is captopril versus ramipril, giving a treatment proportion of $0.05/(0.55 + 0.05) = 0.083$. For the overlap coefficient, because Supplementary Figure S2 of Xie et al. shows high overlap between the propensity score distributions for ACEi and ARB users, the investigator expects similarly good overlap among users of different ACEi and selects an overlap coefficient of 0.90.

The remaining inputs differ by outcome. For SBP, the investigator considers a difference of 5 mmHg between two ACEi clinically meaningful and takes the SD of 16.6 mmHg reported by a systematic review of RCTs of ACEi;[38] Cohen’s d is then $5/16.6 = 0.30$. Because the characteristics that predict which ACEi a patient is prescribed are unlikely to be strong predictors of SBP, the investigator sets a confounding coefficient of 0.01 (weak confounding). For MACE, the target marginal HR is set to 0.9, about the magnitude of the hazard ratio for all-cause mortality between ACEi and ARB reported by Xie et al., and the event rate is set to 6.36% for all five ACEi, informed by the 5-year cumulative incidence of MACE among ACEi users in the same study. To achieve 80% power, the SBP endpoint requires 2,295 patients (2,300 at a confounding coefficient of 0.05), whereas MACE requires 292,442 patients. Therefore, the UK Biobank cohort (56,231 patients) is far larger than needed for SBP but falls short for MACE.

Clinician and statistical stakeholders identify the comparison among the two most commonly prescribed ACEis, ramipril and lisinopril, as the most scientifically important and therefore choose this comparison when examining MACE outcomes. In contrast, all 10 comparisons are preserved for SBP. This gives 11 tests with an alpha of $0.05/11 = 0.0045$, and, for MACE, a treatment proportion of $0.20/(0.55 + 0.20) = 0.267$, which together reduce the required sample size to 100,828. Because this comparison includes only the ramipril and lisinopril users, about three quarters of the UK Biobank cohort (42,173 patients), the power is only 32.3%. To answer the MACE question with higher precision, the investigator plans to access the Clinical Practice Research Datalink (CPRD), an alternative data source that contains UK primary care records of more than 20 million patients seen in the National Health Service from 1987 to 2024, which can potentially be linked to hospital data in England to capture MACE.[39] Given that the prevalence of measured hypertension is approximately 30% in England and 46.1% of people with diagnosed hypertension are prescribed an ACEi,[40] the CPRD likely contains about 2 million potentially eligible ACEi users and can thus provide precise estimates even under the original design with 20 hypothesis tests, making it an appealing data source.

*Commentary:* This example illustrates two further uses of power calculations in more complex study designs. First, the same data source can be adequate for testing one endpoint but fail to provide a precise estimate for another, and thus power should be calculated for each planned endpoint to guide design choices tailored to each. Second, power calculations show investigators to what extent the data at hand can answer each part of their scientific question, and thus prompt reconsideration of the optimal data source and of the resources to be allocated or acquired. In this example, the MACE comparisons set aside can still be prespecified as secondary analyses to inform future studies, which also guards against selectively reporting those that happen to be statistically significant. More importantly, power calculations reveal the limitations of the current design and prompt the investigator to seek additional data sources before investing monetary, computational, and human resources in an underpowered study.

# EXTENSION AND FURTHER TOPICS

## Subgroup analyses and heterogeneous treatment effects

The power analysis method described in this article is developed for the overall treatment effect of a target population. Investigators often also wish to assess whether the treatment effect varies across subgroups,[41] for example, by age, sex, or comorbidity status. In the presence of effect heterogeneity, the power for the overall treatment effect is not informative about that of the subgroup effects. Subgroup analyses face the additional requirement of adequate power within each subgroup and multiple subgroup tests require multiplicity adjustment; therefore, the required sample size increases quickly as the number of subgroups increases. The sample size or power of each subgroup analysis can be calculated in the same way as for the overall treatment effect, with inputs such as the overlap coefficient and effect size referring to that subgroup and the type I error rate split among the subgroup tests. We recommend that subgroup analyses and heterogeneity assessments be planned separately and explicitly, with their own power calculations, and be clearly designated as primary or secondary objectives in the protocol before the study starts.

## Power analysis for machine learning models

Machine learning methods, such as causal forests, gradient boosting machines, Bayesian additive regression trees, and double machine learning,[42-45] are increasingly used in comparative effectiveness research. These methods are powerful in capturing complex patterns in large databases, but fitting them requires tuning of hyperparameters, usually via cross-validation. Tuning brings additional uncertainty into the analysis that is not accounted for by the formulas in this article, which are derived for prespecified regression models of the propensity score and the outcome. Studies that plan to use machine learning methods therefore generally require a, often much, larger sample size than that produced by our formulas, which should be regarded as a lower bound in this setting. How much tuning inflates the variance of the treatment effect estimate, and hence how much larger the sample size needs to be, remains an open question.

## The gap between design and analysis

The method described in this article, as in any power analysis, is derived under specific assumptions about the data and the analysis, and the stated power or sample size is reliable when the eventual analysis does not depart far from the planned analysis and the assumed models reasonably reflect the data. The formulas assume a logistic regression model for the propensity score; for continuous and binary outcomes, they further assume a restricted mean outcome model with a homogeneous treatment effect, and for time-to-event outcomes, a Cox proportional hazards model. If the eventual analysis uses a fundamentally different model, for example, a non-proportional hazards model, the realised variance may differ from what the formula predicts, and the study may be under- or overpowered relative to the stated target.

In real world studies, the actual sample size will be inevitably affected by many logistical and budgetary factors that might change during the study period and thus is almost never the same as the initial planned size. Therefore, the notion of a “precise” power analysis, *per se*, is not meaningful. Instead, the primary value of power analysis is to provide a ballpark estimate of sample size to prevent blatantly implausible study designs early on. Given that underpowered studies are much more common than overpowered studies in practice, we believe that a conservative estimate of the sample size is preferable to the opposite, which means planning with fewer assumptions at the design stage. For example, an outcome regression or doubly robust methods[19 46] that combine propensity score and outcome modeling can sometimes reduce standard error and thus reduce the required sample size in theory. However, this gain hinges on the outcome model being correctly specified,[47] which we regard as a tall order before seeing the actual data. In contrast, the formulas in this article do not rely on such strict model assumptions and are thus more robust at the cost of being conservative. It is also worth noting that statistically, the closer an observational study is to its targeted trial, e.g. with good covariate overlap, the less the required sample size differs between different methods. When poor overlap is expected, confounding bias is arguably the dominating concern instead of lack of power, and thus primary effort should be placed on confounding control rather than on increasing power.

## Choosing the inputs of a power analysis

Every power analysis depends on inputs that reflect investigators’ prior beliefs about features of a study not yet conducted, and its result is only as credible as those inputs. Interpretable and simple inputs are therefore critical: investigators, reviewers and funders must be able to understand, judge and question them. The method in this article meets these requirements. Beyond the inputs shared with RCTs, it needs at most two more, the overlap coefficient and the confounding coefficient, both bounded between 0 and 1 and having a direct clinical meaning. Investigators can specify them from clinical knowledge, such as real-world prescribing practices, and from benchmark values in existing studies. When data are available, they can estimate the inputs directly. Because the coefficients have reference values that apply to any study, sensitivity analysis only requires varying one or two numbers over a fixed range. Each scenario then corresponds to a plain statement about the study, such as “overlap is moderate instead of good”.

Other approaches lack these features. The variance inflation factor method assumes the variance inflation itself, which is what a power analysis aims to determine. Without individual data, the factor is not connected to any interpretable feature of the study and is often set ad hoc. It is also unbounded and its scale differs across populations and endpoints, so it has no common range to vary over. Moreover, varying it does not reveal which feature of the study is being examined. Simulation-based power analysis, at the other extreme, assumes the full data-generating mechanism: how confounders are distributed and how they drive treatment selection and the outcome. These many assumptions are hard to judge in advance, even with data in hand. A handful of simulated scenarios can hardly cover the mechanisms that may generate the study data, so the resulting power reflects those scenarios but not necessarily the planned study.

Whichever method is used, the stated power and sample size depend critically on the input values, and small deviations may meaningfully change the required sample size, particularly when overlap is poor. When prior studies or preliminary data, such as those from a pilot study or an initial query of the planned database, are available, we recommend using them to inform the input values. Investigators should state the source and rationale of each input value and report sensitivity analyses over a range of plausible values. They should also treat the resulting sample size as an informed estimate instead of a hard threshold.

# ACKNOWLEDGEMENTS

We thank Laine Thomas, Emily O’Brien, Constantine Frangakis, and Mei-Cheng Wang for insightful discussions.

# CONTRIBUTORS

CY, JBL and FL wrote the first draft of the article, with important contributions and revisions from all authors at multiple stages. FL, CY, BL and XZ developed the statistical methods described in this article. JBL and FL selected the clinical examples. BMG and JBL provided clinical contexts that motivated the methodological development. CY, BL and FL developed the online calculator and the PSpower package in R, with the assistance of Anthropic’s LLM Claude Opus 5.5. FL is the guarantor.

# FUNDING

This research is partially supported by a Duke University grant to the Observational Research Building Interdisciplinary Therapeutic Advances (ORBIT) Hub.

# COMPETING INTERESTS

The authors declare no competing interests.

# ETHICAL APPROVAL

Ethical approval was not required as this study does not report research.

# PATIENT CONSENT

Patient consent was not required as this study does not report research.

# DATA AVAILABILITY

The PSpower R package is available on CRAN (https://CRAN.R-project.org/package=PSpower). The online calculator is at https://www.power-calculator.com. The benchmark datasets are publicly available from the sources listed in the supplementary material. No new primary data were generated for this article.

# FIGURES

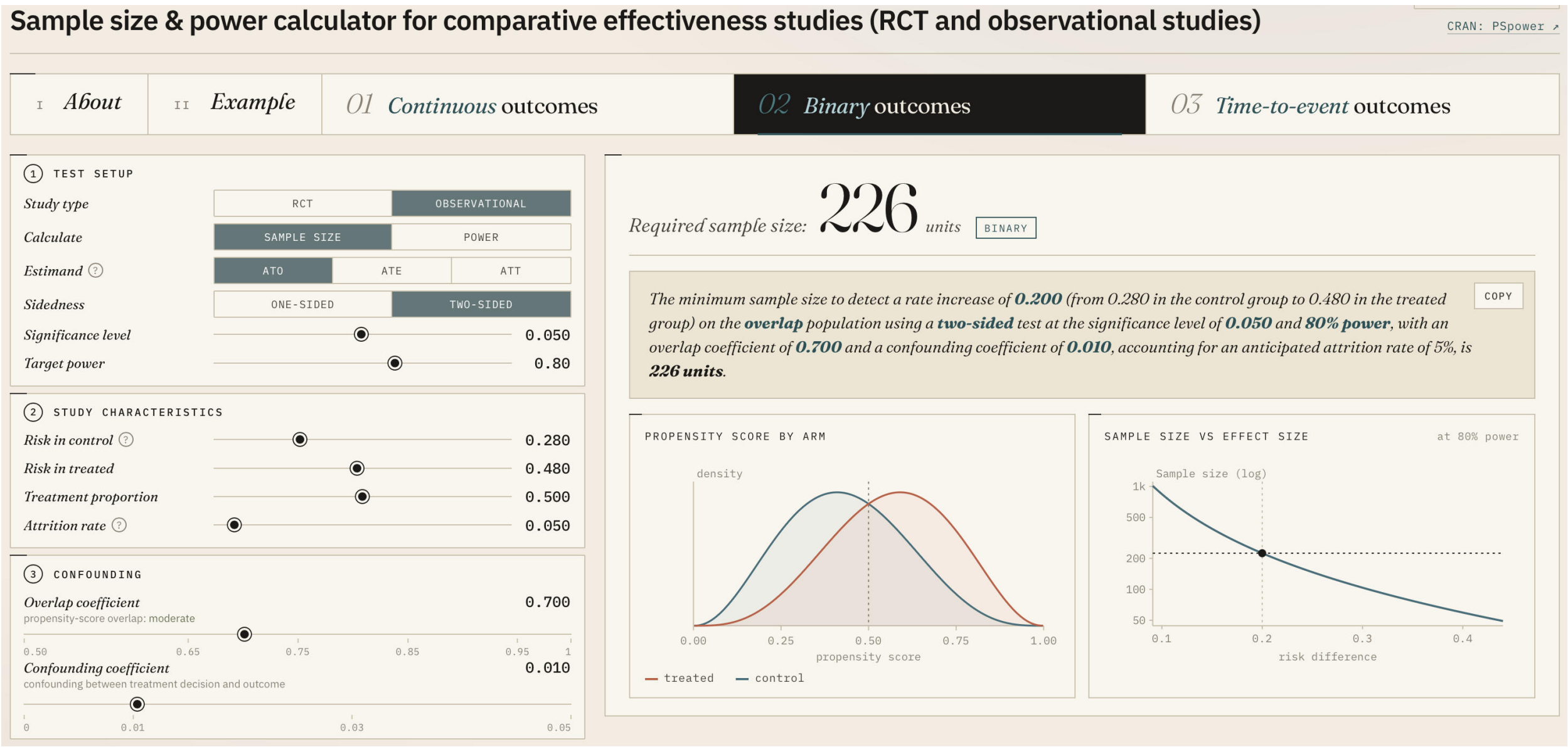

**Figure 1:** Screenshot of the online calculator with the setup and inputs of Example 1.

# Supplementary material for “Sample size and power calculations for observational comparative studies: methods and software”

## S1 LITERATURE SURVEY

We searched PubMed on October 7, 2026 with criteria 1 to 4 below, which returned 1090 records. By reading the titles and abstracts of the retrieved records, we removed trials, reviews, meta-analyses, news items, editorials, and case reports, and among the remaining records we identified 240 comparative effectiveness studies that met criterion 5. We classified a study as retrospective if it analysed existing data and prospective if it analysed data to be generated and collected after the study initiation. We read the full text of every study and recorded whether it reported a power, sample size, or precision calculation. 12 (67%) out of the 18 prospective studies, and 13 (6%) out of the 222 retrospective studies reported such a calculation.

Criteria:

1. Journal: N Engl J Med, Lancet, JAMA, BMJ, or Ann Intern Med.

2. Publication date: October 1, 2021 to October 1, 2026.

3. Observational design, at least one of: (a) MeSH term: Cohort Studies, Case-Control Studies, or Cross-Sectional Studies; (b) publication type Observational Study; (c) for records not indexed for MEDLINE, the word cohort, observational, cross-sectional, case-control, registry, prospective, or retrospective in the title or abstract.

4. Publication type none of: Randomized Controlled Trial, Clinical Trial, Meta-Analysis, Systematic Review, Review, Letter, Comment, Editorial, News, Case Reports, Published Erratum.

5. Comparative effectiveness research: the exposure is a health care intervention that could be chosen, compared with an explicit alternative, on a patient health outcome (effectiveness or safety).

PubMed query for criteria 1-4: *("N Engl J Med"[ta] OR "Lancet"[ta] OR "JAMA"[ta] OR "BMJ"[ta] OR "Ann Intern Med"[ta]) AND ("2021/10/01"[dp] : "2026/10/01"[dp]) AND (("Cohort Studies"[mh] OR "Observational Study"[pt] OR "Cross-Sectional Studies"[mh] OR "Case-Control Studies"[mh]) OR ((cohort[tiab] OR observational[tiab] OR cross-sectional[tiab] OR case-control[tiab] OR registry[tiab] OR prospective[tiab] OR retrospective[tiab]) NOT medline[sb])) NOT ("Randomized Controlled Trial"[pt] OR "Clinical Trial"[pt] OR "Meta-Analysis"[pt] OR "Systematic Review"[pt] OR "Review"[pt] OR "Letter"[pt] OR "Comment"[pt] OR "Editorial"[pt] OR "News"[pt] OR "Case Reports"[pt] OR "Published Erratum"[pt])*

# S2 OVERLAP AND CONFOUNDING COEFFICIENTS FROM EXISTING DATA

Table 2 of the main text reports the overlap coefficient $\varphi$ and the confounding coefficient $\rho^2$ estimated from four public observational datasets. This section describes how both coefficients are estimated from existing data. The R code scripts are provided for each dataset (rhc.R, nhefs.R, birthwt.R and lindner.R).

Throughout, $Z = 1$ denotes a treated patient and $Z = 0$ a control patient, $X$ the baseline covariates, $Y$ the outcome, and $e(X) = \Pr(Z = 1 \mid X)$ the propensity score.

## S2.1 Overlap coefficient

Let $f_1$ and $f_0$ be the densities of the propensity score among treated and control patients. The overlap coefficient is the area shared by the two densities,[1 2]

$$\varphi = \int_0^1 \min\{f_1(u), f_0(u)\}\, du.$$

Because $f_1(u) = u\, f(u)/r$ and $f_0(u) = (1 - u)\, f(u)/(1 - r)$ by Bayes' rule, where $f$ is the density of the propensity score among all patients and $r = \Pr(Z = 1)$ is the treatment proportion, the overlap coefficient can be computed without estimating densities,

$$\varphi = E\left[\min\left\{\frac{e(X)}{r}, \frac{1 - e(X)}{1 - r}\right\}\right].$$

With existing data on $n$ patients, following Yang et al.,[2] we fit a logistic regression of the treatment on the baseline covariates, obtain the fitted propensity scores $\hat{e}_1, \ldots, \hat{e}_n$, and estimate

$$\hat{\varphi} = \frac{1}{n} \sum_{i=1}^{n} \min\left\{\frac{\hat{e}_i}{\hat{r}}, \frac{1 - \hat{e}_i}{1 - \hat{r}}\right\},$$

where $\hat{r}$ is the observed proportion of treated patients.

## S2.2 Confounding coefficient

Liu et al.[3] define the confounding coefficient as

$$\rho^2 = \text{cor}^2\{Y(1), W\},$$

where $W = \beta_0 + \beta^\top X$ is the linear predictor of the logistic propensity score model, $e(X) = \exp(W)/\{1 + \exp(W)\}$, and $Y(1)$ is the potential outcome under treatment.

We assume the outcome model of Liu et al. with a homogeneous treatment effect $\tau$,

$$Y(z) = f(X) + z\tau + \epsilon,$$

for $z = 0,1$ with an unspecified function $f$ and an error $\epsilon$ that is mean-zero given the baseline covariates, so that $Y(1) = Y(0) + \tau$ for every patient. Following the same paper, we estimate $\tau$ by the overlap weighting estimator,[4 5]

$$\hat{\tau} = \frac{\sum_{i=1}^{n} Z_i\, (1 - \hat{e}_i)\, Y_i}{\sum_{i=1}^{n} Z_i\, (1 - \hat{e}_i)} - \frac{\sum_{i=1}^{n} (1 - Z_i)\, \hat{e}_i\, Y_i}{\sum_{i=1}^{n} (1 - Z_i)\, \hat{e}_i},$$

and predict the potential outcome under treatment $Y(1)$ for all patients by

$$\hat{Y}_i(1) = Y_i + \hat{\tau}\,(1 - Z_i).$$

We then estimate $\rho^2$ by the squared sample correlation

$$\hat{\rho}^2 = \text{cor}^2\{\hat{Y}_i(1), \hat{W}_i\},$$

where $\hat{W}_i = \text{logit}(\hat{e}_i)$.

## S2.3 Benchmark datasets

Table S1 summarises the four datasets, all publicly available. In each dataset, the propensity score model is a logistic regression with the baseline covariates in Table S1 as main effects.

Table S1: The four benchmark datasets, with the baseline covariates entering the propensity score model. Raw variable names of treatment and outcomes are in parentheses. Baseline covariates are indicated by raw variable names.

| Dataset | Source | Treatment | Outcome | Baseline covariates |
| --- | --- | --- | --- | --- |
| RHC[6] (5,735 patients, 2,184 treated) | Vanderbilt Biostatistics datasets, hbiostat.org/data/repo/rhc | Right heart catheterization within the first 24 hours of intensive care (swang1) | 30-day survival (dth30) | cat1, cat2, ca, cardiohx, chfhx, dementhx, psychhx, chrpulhx, renalhx, liverhx, gibledhx, malighx, immunhx, transhx, amihx, age, sex, edu, surv2md1, das2d3pc, aps1, scoma1, meanbp1, wblc1, hrt1, resp1, temp1, pafi1, alb1, hema1, bili1, crea1, sod1, pot1, paco21, ph1, wtkilo1, dnr1, ninsclas, resp, card, neuro, gastr, renal, meta, hema, seps, trauma, ortho, race, income |
| NHEFS[7] (1,566 participants, 403 treated) | R package causaldata, data nhefs_complete, https://CRAN.R-project.org/package=causaldata | Quitting smoking between 1971 and 1982 (qsmk) | Weight change from 1971 to 1982 in kilogram (wt82_71) | sex, race, age, age (squared), education, smokeintensity, smokeintensity (squared), smokeyrs, smokeyrs (squared), exercise, active, wt71, wt71 (squared) |
| Birthwt[8] (189 mothers, 74 treated) | R package MASS, data birthwt, https://CRAN.R-project.org/package=MASS | Smoking during pregnancy (smoke) | Birth weight in gram (bwt) | age, lwt, race, ptl, ht, ui, ftv |
| Lindner[9] (996 patients, 698 treated) | R package PSAgraphics, data lindner, https://CRAN.R-project.org/package=PSAgraphics | Abciximab added to percutaneous coronary intervention (abcix) | Cardiac-related cost within 6 months in US dollars (cardbill) | stent, height, female, diabetic, acutemi, ejecfrac, ves1proc |